\documentclass[journal]{IEEEtran}
\usepackage{cite}
\usepackage{amsmath,amssymb,amsfonts}
\usepackage{graphicx}
\usepackage[caption=false,font=footnotesize,labelformat=simple]{subfig}
  
\usepackage{bm}
\usepackage[hidelinks]{hyperref}
\usepackage{xcolor}

\newcommand{\jj}{\jmath}
\newcommand{\mb}[1]{\mathbf{#1}}
\newcommand{\Hm}{\mathsf{H}}
\newcommand{\Tm}{\mathsf{T}}
\newcommand{\md}[2]{\left(#1\right)_{#2}}
\newcommand{\E}{\mathbb{E}}
\DeclareMathOperator*{\argmax}{arg\,max}

\begin{document}
\bstctlcite{IEEEexample:BSTcontrol}   

\title{Angle-Coded Temporal Focusing for Low-Latency
Beam, Delay, and Doppler Acquisition}

\author{Ayoub~Ammar~Boudjelal
and~H\"{u}seyin~Arslan,~\IEEEmembership{Fellow,~IEEE}%
\thanks{The authors are with the Department of Electrical and Electronics
Engineering, Istanbul Medipol University, Istanbul 34810, T\"{u}rkiye
(e-mail: ayoub.ammar@std.medipol.edu.tr; 
huseyinarslan@medipol.edu.tr).}}

\markboth{}{}

\AddToHook{shipout/foreground}{\put(0.13\paperwidth,-0.035\paperheight){\parbox[t]{0.74\paperwidth}{\footnotesize\centering This work has been submitted to the IEEE Internet of Things Journal for possible publication. Copyright may be transferred without notice, after which this version may no longer be accessible.}}}
\maketitle

\begin{abstract}
Beam acquisition in 5G New Radio (NR) sweeps synchronization signal
blocks over a codebook and feeds back only quantized received powers,
so its latency scales with the codebook size. This paper studies
angle-coded temporal focusing (ACTF), a pilot for fully digital arrays
in which every antenna transmits the same Zadoff-Chu sequence with an
antenna-specific cyclic shift. When the sequence length is the square
of the shift, this cyclic-shift training is shown to radiate a different
DFT beam in every sample with constant-modulus antennas, which encodes
the departure angle in the arrival time of focused pulses. A
two-dimensional Zak transform followed by a fixed re-indexing converts
one received block at a single-antenna user equipment (UE) into the
beamspace-delay channel, and the angle estimate reaches the Cram\'er-Rao
bound above threshold. Doppler and frequency offsets
displace the beam and delay coordinates by the same integer, which a
pair of up- and down-chirp blocks removes with a coherent or a
non-coherent receiver, and an extension to monostatic sensing is
derived. Among comb,
cyclic-delay, circulating-code, and rainbow-beam pilots of equal energy,
ACTF is the only one that both provides the multipath channel and
tolerates frequency offsets of several subcarriers without a frequency
search. With NR numerology, one ACTF block fits in one OFDM symbol, and
for the considered NR configuration, simulations indicate 16-fold and
108-fold shorter acquisition than symbol-level and SSB sweeps,
respectively, when the link budget is not the limiting factor.
\end{abstract}


\section{Introduction}
\label{sec:intro}

\IEEEPARstart{A}{t} millimeter-wave and higher frequencies, the path
loss is compensated by the beamforming gain of large antenna arrays
\cite{rappaport2013millimeter,heath2016overview}. The base station (gNB)
and the user equipment (UE) must therefore agree on a beam pair before
any directional data transmission can take place, and the time and
overhead spent on this step directly limit the latency of initial
access, handover, and beam recovery. In 5G New Radio (NR), this task is
carried out by the beam management framework
\cite{giordani2019tutorial,3gpp38802}, whose design reflects the analog
and hybrid arrays of the first millimeter-wave deployments
\cite{mendez2016hybrid}.

Beam management in NR consists of three procedures
\cite{3gpp38802,3gpp38214}. In P-1, the gNB sweeps its transmit (Tx)
beams over synchronization signal blocks (SSBs) while the UE scans its
receive (Rx) beams; in P-2 and P-3, the beams are refined on channel
state information reference signals (CSI-RSs). Each SSB occupies four
OFDM symbols \cite{3gpp38211}, and up to 64 SSBs in FR2 are confined to a
5-ms half-frame repeated every 20\,ms during initial cell search
\cite{3gpp38213}. For each
beam, the UE measures the layer-1 reference signal received power
(L1-RSRP) \cite{3gpp38215} and reports up to four beam indices, with a
7-bit RSRP value in 1-dB steps for the strongest beam and coarser
differential values for the others \cite{3gpp38214,3gpp38133}.

From a physical-layer perspective, this procedure has several
limitations. First (L1), the acquisition latency and overhead increase
linearly with the number of beams. Analog and hybrid arrays can only
switch beams at OFDM-symbol boundaries, so every candidate beam occupies
at least one symbol, and four in the case of an SSB, even when the link
budget would allow a much shorter dwell; joint Tx-Rx sweeping further
multiplies this cost \cite{giordani2016initial,barati2015directional}.
Second (L2), the L1-RSRP report contains neither phase nor delay
information. The gNB learns which beam is the strongest, but nothing
about the multipath structure observed through it, and obtaining the full
beamforming gain in frequency-selective channels requires additional
multi-port CSI-RS transmission and CSI reporting
\cite{onggosanusi2018modular}. Third (L3), selecting the best of $N_t$
DFT beams leaves an angular error of up to half a beamwidth, which
corresponds to a gain loss of up to $3.9$\,dB, and the RSRP quantization
restricts any interpolation between neighboring beams. Fourth (L4),
before fine frequency synchronization, phase coherence cannot be
maintained across the sweep, which is therefore evaluated
non-coherently. Finally (L5), an RSRP sweep provides no range or Doppler
information, so that sensing requires dedicated radar waveforms
\cite{liu2022integrated,sturm2011waveform}.

These limitations become more significant in 6G, where arrays in the
upper mid-band (FR3) and at sub-THz frequencies will be larger and
partly fully digital \cite{kang2024cellular,yang2018digital}, which
enlarges the codebook but removes the one-beam-per-symbol constraint. At the same time, integrated sensing and communication
(ISAC) expects pilots to reveal the propagation geometry, namely the
angles, delays, and Doppler shifts of the paths, rather than only to
select a beam \cite{liu2022integrated}. A fully digital gNB can transmit
a different waveform on every antenna, which raises the question of
whether one short pilot can acquire the beam, the delay profile, and the
Doppler of the channel at once, while keeping the low peak-to-average
power ratio (PAPR) that power amplifiers favor \cite{joung2015survey}
and a receiver complexity that a single-antenna UE can afford.

In this paper, we study angle-coded temporal focusing (ACTF), a pilot in
which every antenna of a digital array transmits the same Zadoff-Chu
chirp of length $P^2$, cyclically shifted by $P$ samples per antenna. Such
cyclic-shift training is well established for channel estimation
\cite{fragouli2003training,biguesh2006training}; here we look at it from
the perspective of beam acquisition. With this particular length and
shift, the array radiates a different DFT beam in every sample, so that a
full beam sweep is completed within one OFDM symbol, and the departure
angle of each path is mapped to the arrival time of a focused pulse at
the UE. A Zak transform at the UE then separates the beam and the delay
of every path into two axes of a single map, and the interaction of the
chirp with Doppler leads to two invariants that make the acquisition
robust to frequency offsets when an up-chirp and a down-chirp block are
combined. The resulting pilot fits into one 120-kHz NR symbol and
reduces the acquisition time by more than an order of magnitude compared
with symbol-level and SSB sweeps when the link budget is not the
limiting factor.

\subsection{Related Work}
\label{sec:related}

\subsubsection{Fast beam training}
Multi-level and hierarchical codebooks reduce the number of probes from
$\mathcal{O}(N_t)$ to $\mathcal{O}(\log N_t)$ \cite{hur2013millimeter,
wang2009beam,xiao2016hierarchical,alkhateeb2014channel}. These schemes
require feedback after each stage, and the low gain of the wide beams
used in the first stages makes them prone to error propagation at low
SNR. Compressive approaches exploit angular sparsity
\cite{alkhateeb2015compressed,marzi2016compressive}, Agile-Link hashes
the array into multi-armed beams \cite{hassanieh2018fast}, and learning
methods predict the beam from side information \cite{alrabeiah2020deep}.
In analog or hybrid arrays \cite{mendez2016hybrid}, however, every
probing pattern still occupies at least one OFDM symbol.

\subsubsection{Frequency-coded beams}
In true-time-delay (TTD) arrays, the beam direction varies with
frequency, and each subcarrier probes a different angle. These
``rainbow'' beams enable single-shot training \cite{yan2019wideband,
boljanovic2021fast,wadaskar2025fast} and alignment-free multiple access
\cite{li2022rainbow}; joint phase-time arrays generalize the idea
\cite{ratnam2022joint}, and delay-phase precoding uses the same
hardware against beam squint \cite{dai2022delay}, which stems from the
spatial-wideband effect \cite{wang2018spatial}. Such designs depend on
TTD networks, and their angular resolution is governed by the
bandwidth-aperture-delay product. Frequency diverse arrays (FDA) apply
small per-element carrier offsets, which produces range-angle coupled
beampatterns that sweep in time \cite{antonik2006frequency,
wang2015frequency}. In the circulating codes of MIMO radar, all antennas
transmit the same code delayed by one sample per antenna, so that the
beam scans the space during the pulse \cite{babur2013space}.
Time-modulated arrays and space-time-coding metasurfaces switch element
excitations periodically, which spreads energy into angle-dependent
harmonics \cite{maneiro2017time,zhang2018space}.

\subsubsection{Cyclic shifts, chirps, and delay-Doppler processing}
Cyclic delay diversity (CDD) sends the same OFDM symbol from all antennas
with different cyclic shifts \cite{dammann2001standard}. For channel
estimation, cyclically shifted constant-amplitude zero-autocorrelation
(CAZAC) sequences are optimal training for multi-antenna
frequency-selective channels \cite{fragouli2003training,
barhumi2003optimal,biguesh2006training}, a principle used by the
cyclic-shift ports of LTE/NR reference signals and random-access
preambles \cite{sesia2011lte,3gpp38211}. Zadoff-Chu (ZC), Frank, and
generalized chirp-like sequences \cite{chu1972polyphase,frank1962phase,
popovic1992generalized} have a $P\times P$ polyphase structure when their
length is $P^2$. The discrete Zak transform \cite{bolcskei1997discrete}
is the delay-Doppler representation behind Zak-OTFS
\cite{mohammed2022otfs,mohammed2023otfs}, which builds on OTFS
\cite{hadani2017orthogonal}, and chirp waveforms such as affine
frequency division multiplexing (AFDM) \cite{bemani2023affine} exploit
the delay-Doppler coupling that linear frequency modulation (LFM) radar
has long used \cite{levanon2004radar}.

\subsubsection{Positioning of this work}
The ACTF transmit signal belongs to the cyclic-shift CAZAC family, and
its least-squares (LS) channel estimate is the standard one
(Section~\ref{sec:ls}), so the novelty does not lie in the estimator.
ACTF can also be viewed as a circulating code \cite{babur2013space} with
a delay of $P$ samples instead of one and a chirp of length $P^2$. This
choice, which a unit delay does not provide, turns the training into an
exact DFT beam sweep at the sampling rate, keeps the per-antenna taps
separable over $P$ samples, and makes the Doppler displacement an
integer in both coordinates. Compared with the approaches reviewed
above, ACTF probes all beams within one block of $P^2$ samples instead
of one or more OFDM symbols per beam or probe, returns the delay of
every path, and tolerates a common frequency offset of several
subcarriers when an up/down-chirp pair is used. In return, it requires a
fully digital array, a delay spread below $P$ samples, and a block
timing accuracy of $P$ samples.

\subsection{Contributions and Organization}
The main contributions of this paper are summarized as follows.
\begin{itemize}
\item We prove that the array radiates a different DFT beam in each
  sample, with constant-modulus antennas and isotropic training, and
  derive the resulting angle-to-time focusing law of the far field
  (Section~\ref{sec:waveform}).
\item We show that a Zak transform and a fixed re-indexing at the UE
  provide the beamspace-delay channel in white noise, and we develop
  delay detection, maximum-likelihood and closed-form angle estimators,
  and the corresponding Cram\'er-Rao bound (Section~\ref{sec:zak}).
\item We characterize the effect of Doppler, which displaces the delay
  and beam coordinates by a common integer, and use two Doppler
  invariants and this integer structure to design coherent and
  non-coherent up/down-chirp receivers, including an association rule
  for several paths (Section~\ref{sec:doppler}).
\item We extend ACTF to monostatic sensing with its Cram\'er-Rao bounds
  (Section~\ref{sec:sensing}) and compare it with comb, cyclic-delay,
  circulating-code, and rainbow-beam pilots of equal energy with NR
  numerology (Sections~\ref{sec:practical}-\ref{sec:results}).
\end{itemize}

Section~\ref{sec:model} introduces the system model,
Sections~\ref{sec:waveform}-\ref{sec:sensing} develop the waveform, the
receiver, the Doppler pair, and sensing, Section~\ref{sec:practical}
discusses NR integration, Section~\ref{sec:results} presents numerical
results, and Section~\ref{sec:conclusion} concludes the paper.

Notation: $(\cdot)^\Tm$, $(\cdot)^*$, $(\cdot)^\Hm$ denote transpose,
conjugate, and conjugate transpose, $\md{x}{P}$ is $x$ modulo $P$ in
$[0,P)$, and $\delta_P[k]=1$ if $k\equiv0\pmod P$ and $0$ otherwise.
The names P-1/P-2/P-3 are unrelated to the code length $P$.

\begin{figure*}[!t]
\centering
\includegraphics[width=\textwidth]{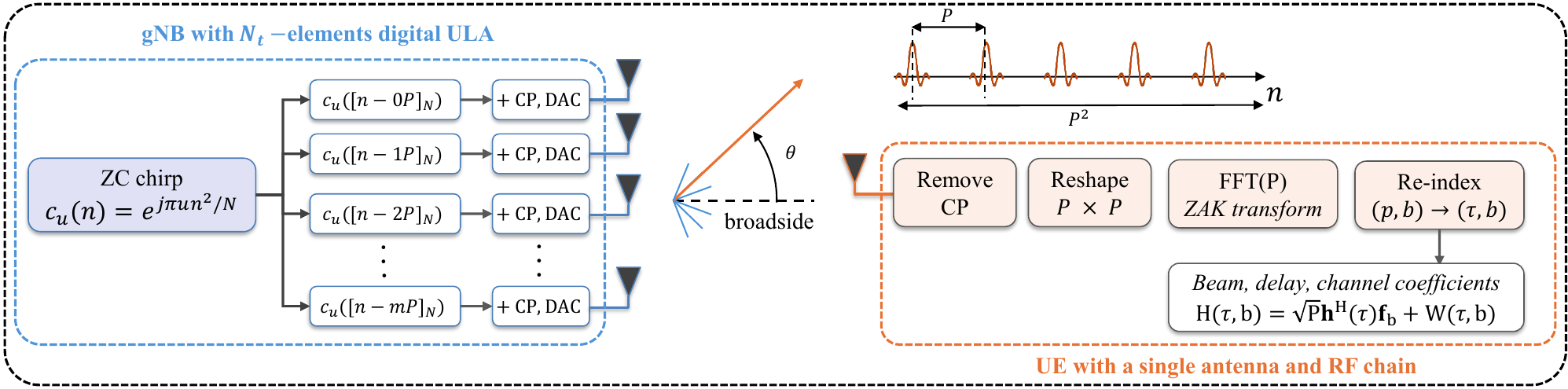}
\caption{ACTF system architecture. The gNB feeds one ZC chirp to all
antennas with cyclic shifts $mP$, which by \eqref{eq:sweep} is a
sample-rate DFT beam sweep with constant-modulus antennas. The UE
receives focused pulses whose position within each period of $P$
samples encodes angle and delay, \eqref{eq:hit}. A $P\times P$ Zak
transform and a fixed re-indexing return the beam-delay map
$H[\tau,b]$ of \eqref{eq:H}.}
\label{fig:system}
\end{figure*}

\section{System Model}
\label{sec:model}

The gNB has a fully digital uniform linear array (ULA) of $N_t$ elements
with spacing $d$ and wavelength $\lambda$, sampled at $F_s=1/T_s$ (also
the occupied bandwidth), with total power $\|\mb{x}[n]\|^2=1$ per sample;
the overall architecture is shown in Fig.~\ref{fig:system}. A departure
angle $\theta$ corresponds to the spatial frequency
$\psi=(d/\lambda)\sin\theta$ and to the steering vector
$\mb{a}(\psi)=[1,e^{\jj2\pi\psi},\ldots,e^{\jj2\pi(N_t-1)\psi}]^\Tm$
\cite{vantrees2002optimum}. The channel to a single-antenna UE has $L$
paths; path $\ell$ has gain $\alpha_\ell$, spatial frequency $\psi_\ell$,
integer delay $\tau_\ell$ in samples (including residual timing offset),
and Doppler or carrier frequency offset (CFO) $\nu_\ell$ in cycles per
block of $N$ samples. After cyclic-prefix (CP) removal,
\begin{equation}
y[n]=\sum_{\ell=1}^{L}\alpha_\ell\,e^{\jj2\pi\nu_\ell n/N}\,
\mb{a}^\Hm(\psi_\ell)\,\mb{x}\big[\md{n-\tau_\ell}{N}\big]+w[n],
\label{eq:rx}
\end{equation}
$n=0,\ldots,N-1$, with $w[n]\sim\mathcal{CN}(0,\sigma^2)$ i.i.d. The
per-tap multiple-input single-output (MISO) channel is
\begin{equation}
\mb{h}^\Hm[\tau]=\sum_{\ell:\,\tau_\ell=\tau}\alpha_\ell\,\mb{a}^\Hm(\psi_\ell),
\label{eq:htap}
\end{equation}
and the per-sample SNR of a path is $\gamma=|\alpha|^2/\sigma^2$ (without
array gain). We assume a narrowband array, $F_s(N_t-1)d/c\ll1$ (0.025
for $f_c=28$\,GHz, $N_t=16$, $F_s=94$\,MHz) \cite{wang2018spatial}, the
far field, and a maximum delay $\tau_{\max}<P$.

Let $P\ge N_t$ be even and $N=P^2$. The root sequence is the ZC chirp
\cite{chu1972polyphase}
\begin{equation}
c_u[n]=e^{\jj\pi u n^2/N},\qquad u\in\{+1,-1\},
\label{eq:chirp}
\end{equation}
which is $N$-periodic with ideal periodic autocorrelation ($u=+1$:
up-chirp, $u=-1$: down-chirp). Antenna $m\in\{0,\ldots,N_t-1\}$ transmits
the root cyclically shifted by $mP$ samples,
\begin{equation}
x_m[n]=\frac{1}{\sqrt{N_t}}\,c_u\big[\md{n-mP}{N}\big],
\label{eq:xm}
\end{equation}
preceded by a CP of at least $\tau_{\max}$ samples. One block lasts
$T_b=NT_s$. Equation~\eqref{eq:xm} is a CDD or cyclic-shift CAZAC
training \cite{dammann2001standard,fragouli2003training} with a
particular shift and length, whose consequences are analyzed next.

\begin{figure*}[t]
\centering
\subfloat[On grid, $P\psi=5$]{\includegraphics[width=0.32\textwidth]{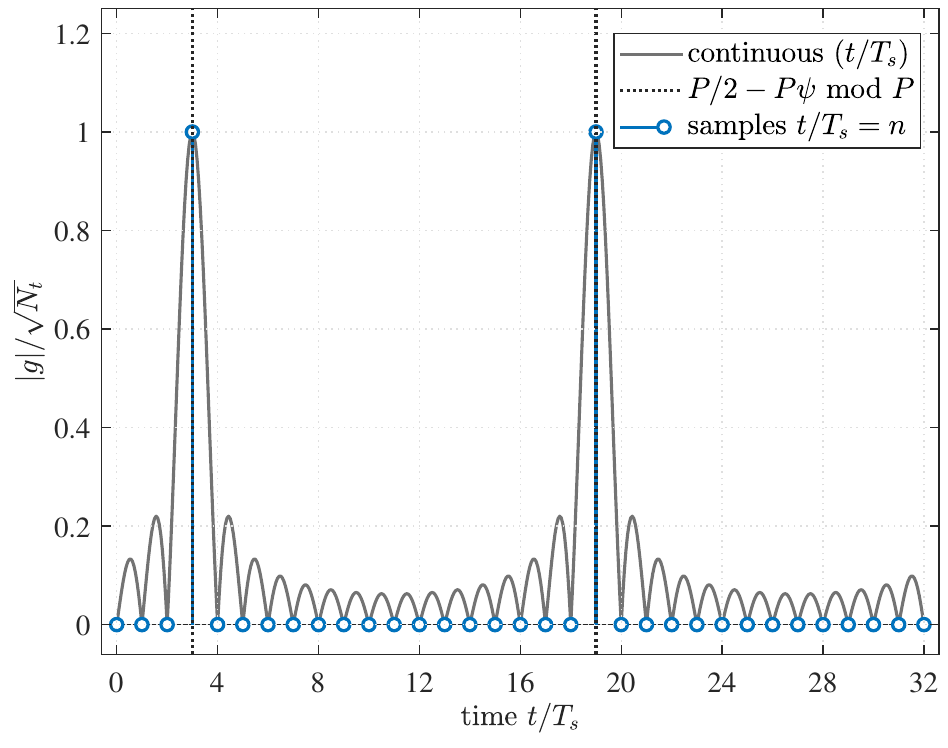}\label{fig:focus_on}}\hfill
\subfloat[Off grid, $P\psi=5.5$]{\includegraphics[width=0.32\textwidth]{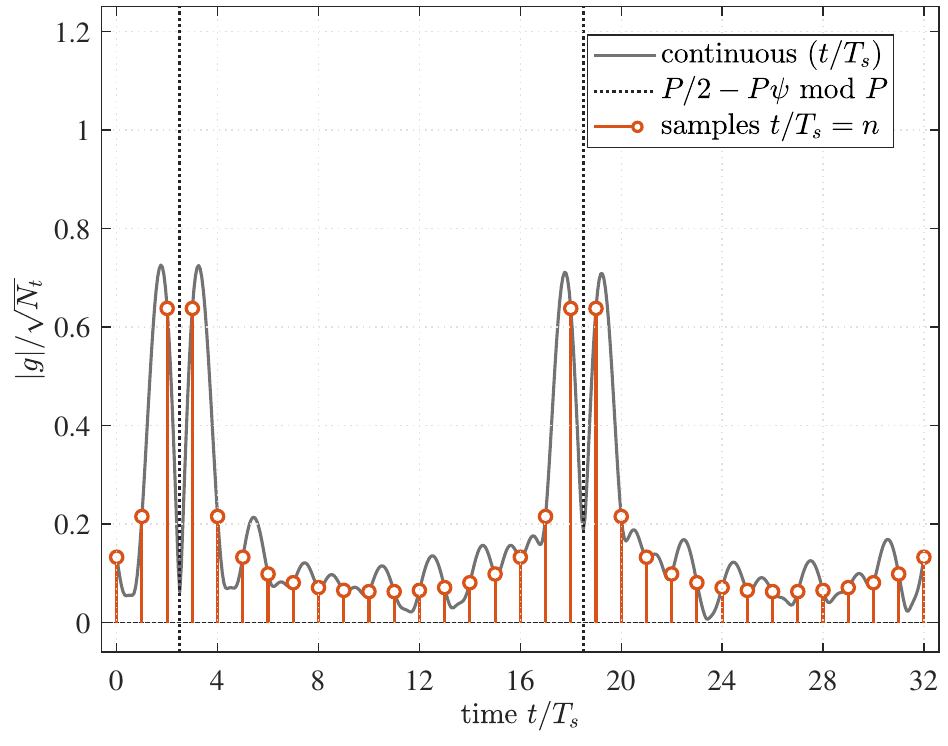}\label{fig:focus_off}}\hfill
\subfloat[$|g(t,\theta)|/\sqrt{N_t}$ versus angle and time]{\includegraphics[width=0.32\textwidth]{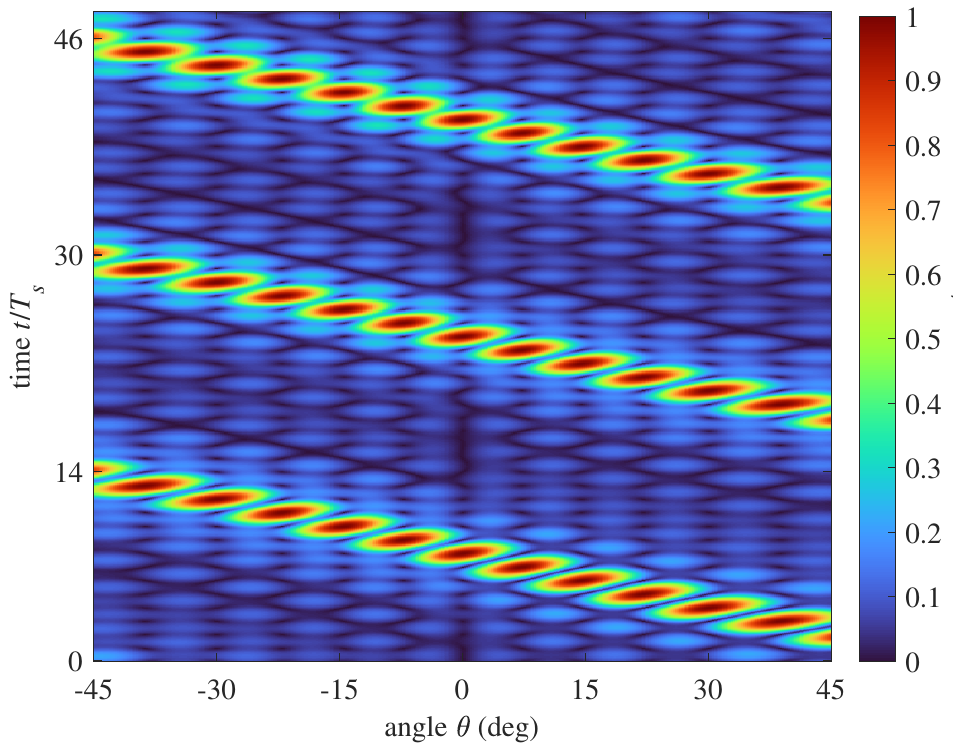}\label{fig:farfield_map}}
\caption{Temporal focusing of the ACTF far field for $N_t=P=16$. (a), (b)
Samples $|g[n]|$ (stems), continuous-time envelope $|g(t)|$ (gray), and
predicted arrival time \eqref{eq:hit} (dotted) for an on-grid and an
off-grid direction. (c) Continuous-time far-field magnitude versus
departure angle and normalized time; the ridges follow \eqref{eq:hit}.}
\label{fig:focusing}
\end{figure*}

\section{Structure of the ACTF Waveform}
\label{sec:waveform}

\subsection{A Shift by $kP$ Is a Frequency Shift}
\label{sec:duality}

For an integer $k$, expanding the square in \eqref{eq:chirp} and using
$N=P^2$ gives $(n-kP)^2/N=n^2/N-2kn/P+k^2$. Since $k^2-k$ is even,
$e^{\jj\pi uk^2}=e^{\jj\pi uk}$, and
\begin{equation}
c_u[n-kP]=c_u[n]\,e^{-\jj2\pi ukn/P}\,e^{\jj\pi uk}.
\label{eq:dual}
\end{equation}
In other words, a cyclic delay of $kP$ samples acts as a frequency shift
of $-uk/P$ cycles per sample, in analogy with the range-Doppler coupling
of LFM pulses \cite{levanon2004radar}. Likewise, writing $n=p+rP$ with
residue $p\in\{0,\ldots,P-1\}$ and period index $r$,
$(p+rP)^2/N=p^2/N+2pr/P+r^2$ and $e^{\jj\pi ur^2}=e^{\jj2\pi r(uP/2)/P}$,
so that
\begin{equation}
c_u[p+rP]=c_u[p]\,e^{\jj2\pi r\,u(p+P/2)/P},
\label{eq:p2}
\end{equation}
i.e., each residue of the chirp is a complex exponential in $r$.

\subsection{The Transmit Vector Is a Sample-Rate DFT Beam Sweep}
\label{sec:sweep}

Let $\mb{f}_b=N_t^{-1/2}[1,e^{\jj2\pi b/P},\ldots,e^{\jj2\pi(N_t-1)b/P}]^\Tm$,
$b\in\{0,\ldots,P-1\}$, be the $P$ DFT beams (oversampled if $P>N_t$);
beam $b$ points to $\psi=b/P$. Inserting \eqref{eq:dual} with $k=m$ into
\eqref{eq:xm} and writing $e^{\jj\pi um}=e^{\jj2\pi m(uP/2)/P}$,
\begin{equation}
x_m[n]=c_u[n]\cdot\frac{1}{\sqrt{N_t}}\,e^{\jj2\pi m\,u(P/2-n)/P}.
\label{eq:s2}
\end{equation}
The second factor is the $m$th entry of $\mb{f}_b$ with $b=u(P/2-n)$, so
\begin{equation}
\mb{x}[n]=c_u[n]\,\mb{f}_{b_n},\qquad
b_n\triangleq\md{u(P/2-n)}{P}.
\label{eq:sweep}
\end{equation}
Accordingly, the array radiates a single DFT beam in each sample,
weighted by the common chirp value. Since $b_n$ depends only on
$p=\md{n}{P}$, we also write $b_p$; conversely, beam $b$ is radiated at
the residue
\begin{equation}
p_b=\md{P/2-ub}{P}.
\label{eq:pb}
\end{equation}
Because $u(p+P/2)\equiv-b_p\pmod P$, \eqref{eq:p2} becomes
\begin{equation}
c_u[p+rP]=c_u[p]\,e^{-\jj2\pi r\,b_p/P},
\label{eq:poly}
\end{equation}
which means that the tone of each residue equals the negative index of
the beam radiated at that residue. Three further properties follow from
\eqref{eq:sweep}. (a) Sweep order: $b_{n+1}=\md{b_n-u}{P}$, so every $P$
consecutive samples visit all $P$ beams once. (b) Constant modulus:
$|x_m[n]|=1/\sqrt{N_t}$ for all $m$ and $n$; after band-limited
interpolation, each antenna transmits the continuous-time envelope of a
single ZC chirp, whose PAPR is low but not zero. (c) Isotropic training:
with $\mb{R}\triangleq\sum_{n}\mb{x}[n]\mb{x}^\Hm[n]$, $|c_u[n]|=1$, and
the one-to-one map $p\mapsto b_p$,
\begin{equation}
\mb{R}=P\sum_{b=0}^{P-1}\mb{f}_b\mb{f}_b^\Hm=\frac{N}{N_t}\mb{I}_{N_t},
\label{eq:iso}
\end{equation}
because the $(m,m')$ entry of $\sum_b\mb{f}_b\mb{f}_b^\Hm$ is
$N_t^{-1}\sum_be^{\jj2\pi(m-m')b/P}$, which equals $P/N_t$ for $m=m'$ and
vanishes otherwise since $0<|m-m'|<P$. Isotropic training is known to be
optimal for channel estimation \cite{biguesh2006training}.

Without the common chirp, $c_u[n]\equiv1$, antenna $m$ would transmit
the tone $e^{-\jj2\pi umn/P}$, an FDA without delay resolution
\cite{antonik2006frequency}; the chirp spreads each antenna over the band
and lets delay and angle be resolved jointly. With a delay of one sample per antenna, as in a circulating code
\cite{babur2013space}, the beam is swept once per block instead of once
every $P$ samples. An analog array cannot
realize \eqref{eq:sweep}, since it would have to be re-steered every
sample, whereas a digital array transmits delayed copies of one sequence
(Fig.~\ref{fig:system}).

\subsection{The Far Field: Angle-to-Time Focusing}
\label{sec:focus}

In direction $\psi$, the noiseless field is
$g[n]\triangleq\mb{a}^\Hm(\psi)\mb{x}[n]=c_u[n]\,\mb{a}^\Hm(\psi)\mb{f}_{b_n}$,
with
\begin{equation}
\mb{a}^\Hm(\psi)\mb{f}_b=\frac{1}{\sqrt{N_t}}\sum_{m=0}^{N_t-1}
e^{-\jj2\pi m(P\psi-b)/P}=\frac{D_{N_t}(P\psi-b)}{\sqrt{N_t}}.
\label{eq:g2}
\end{equation}
Here $D_K(z)\triangleq\sum_{k=0}^{K-1}e^{-\jj2\pi kz/P}$ is the
Dirichlet kernel; summing the geometric series and factoring half of
each exponent,
\begin{equation}
D_K(z)=e^{-\jj\pi(K-1)z/P}\,\frac{\sin(\pi Kz/P)}{\sin(\pi z/P)},
\qquad D_K(0)=K.
\label{eq:dir}
\end{equation}
Hence
\begin{equation}
g[n]=\frac{c_u[n]}{\sqrt{N_t}}\,D_{N_t}\big(P\psi-b_n\big).
\label{eq:focus}
\end{equation}
The following observations can be made. (a) The envelope $|g[n]|$ is
periodic with period $PT_s$. (b) Its maximum occurs when $b_n\equiv
P\psi$, that is, according to \eqref{eq:pb}, at
\begin{equation}
n\equiv P/2-uP\psi\pmod P,
\label{eq:hit}
\end{equation}
which maps the angle linearly (modulo $P$) to the arrival time. (c) For
$P=N_t$ and integer $P\psi$, $\sin(\pi z)=0$ for all integers $z$; hence
$|g[n]|=\sqrt{N_t}$ at \eqref{eq:hit} and $g[n]=0$ at all other samples,
and the energy of the block is concentrated in $N_t$ of its $N$
samples. (d) By \eqref{eq:g2} and Parseval's relation,
$\sum_b|D_{N_t}(P\psi-b)|^2=PN_t$, so $\sum_n|g[n]|^2=N$ in every
direction.

Fig.~\ref{fig:farfield_map} depicts the band-limited continuous-time
field $g(t,\theta)$, whose ridges follow \eqref{eq:hit}. For an on-grid
direction, the energy of a period is focused into one sample
(Fig.~\ref{fig:focus_on}); off grid, it is spread by the Dirichlet
envelope with a straddle loss of up to $3.9$\,dB
(Fig.~\ref{fig:focus_off}). A step of one residue corresponds
to $\Delta(\sin\theta)=\lambda/(Pd)$, which equals the Rayleigh
resolution for $P=N_t$.

\begin{figure*}[t]
\centering
\subfloat[On grid, $P\psi=-3$]{\includegraphics[width=0.243\textwidth]{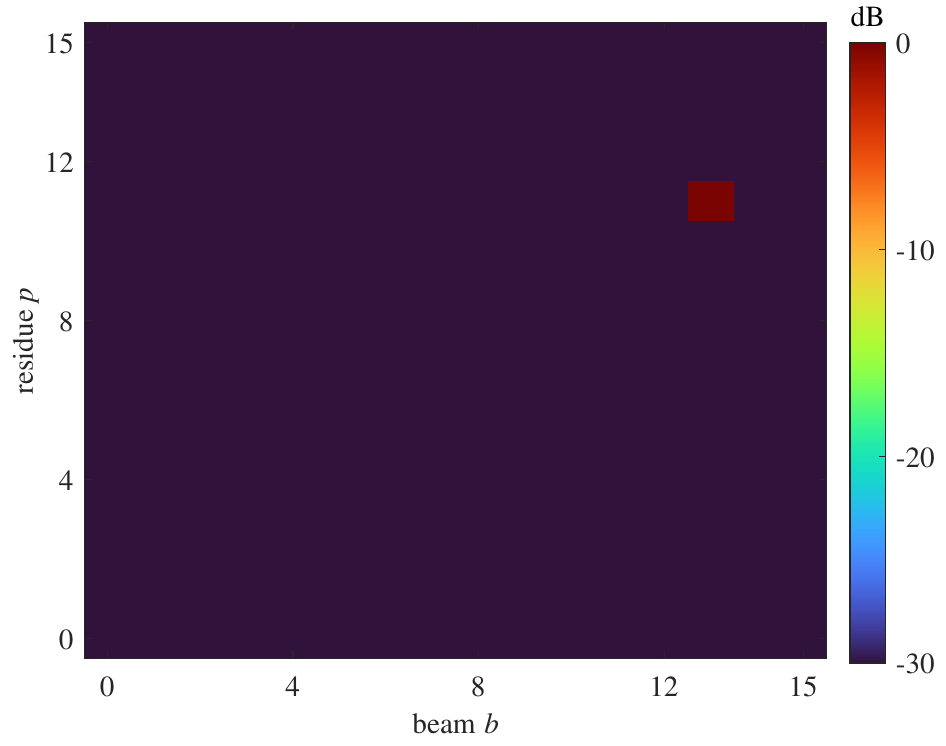}\label{fig:zak_a}}\hfill
\subfloat[Off grid, $P\psi=-3.5$]{\includegraphics[width=0.243\textwidth]{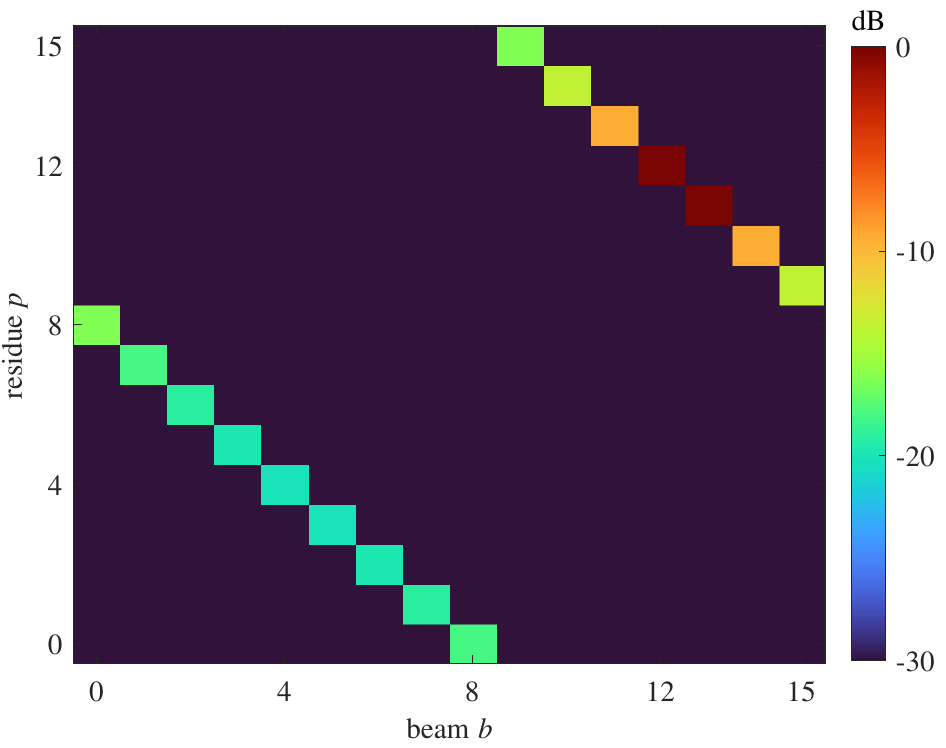}\label{fig:zak_b}}\hfill
\subfloat[Three paths]{\includegraphics[width=0.243\textwidth]{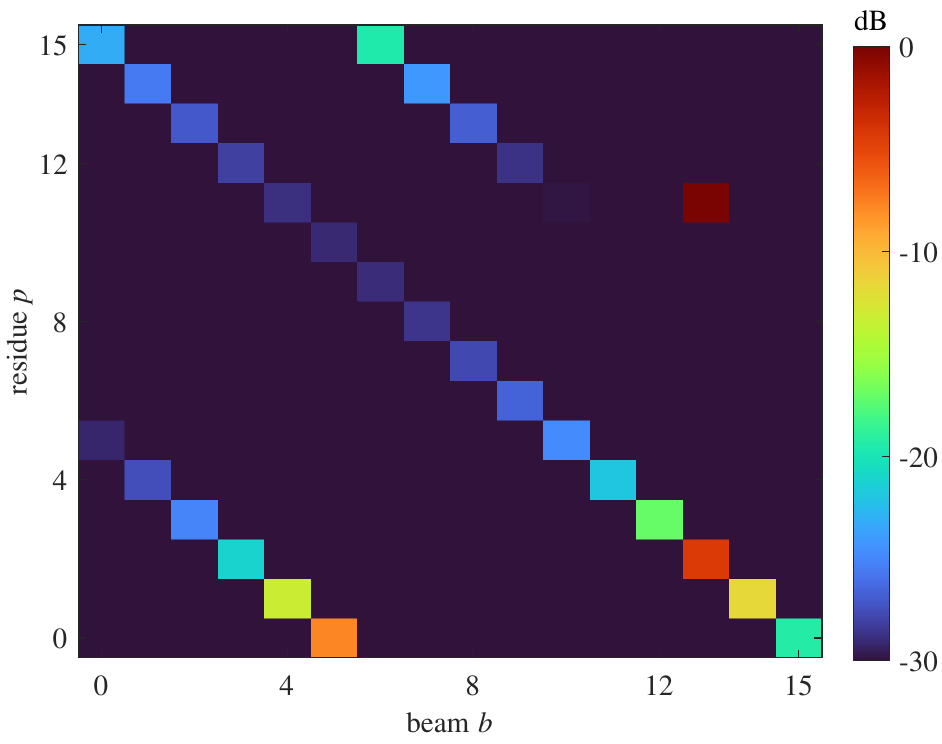}\label{fig:zak_c}}\hfill
\subfloat[{$|H[\tau,b]|$ of (c)}]{\includegraphics[width=0.243\textwidth]{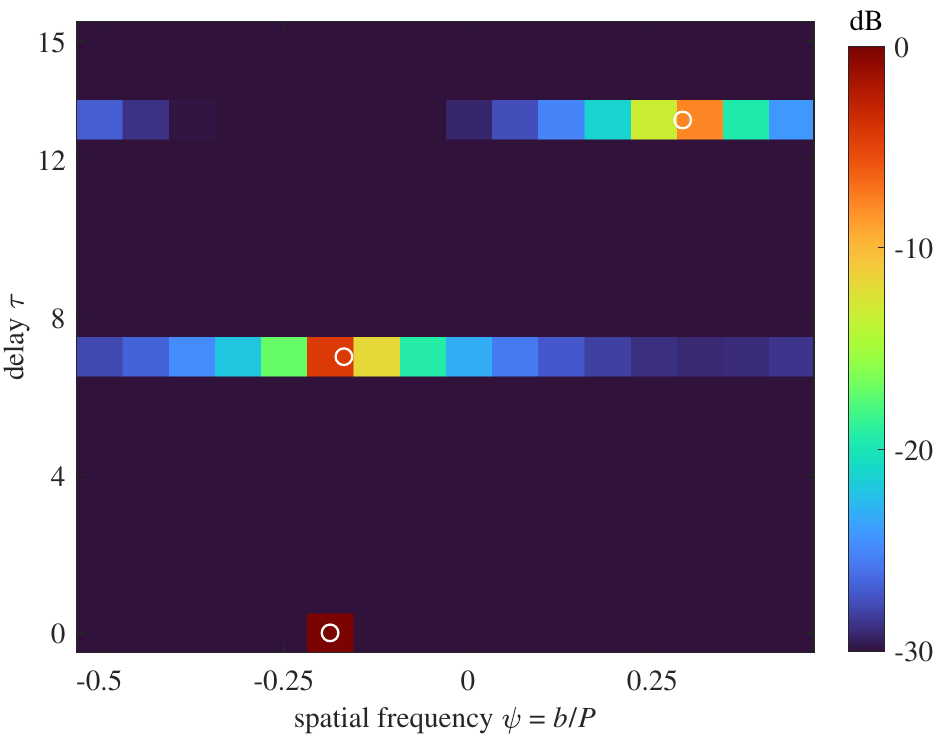}\label{fig:zak_d}}
\caption{Zak-domain magnitude $|Z[p,b]|$ in dB for $N_t=P=16$, $u=+1$.
(a) An on-grid path ($\tau=0$) occupies one cell. (b) Halfway between two
beams, the path spreads along its diagonal as $|D_{N_t}(P\psi-b)|$.
(c) Three paths $(P\psi,\tau)\in\{(-3,0),(-2.7,7),(4.65,13)\}$ on three
diagonals. (d) Beam-delay map of (c) versus $\psi=b/P$; circles mark the
true paths.}
\label{fig:zak}
\end{figure*}
\section{Zak-Domain Receiver}
\label{sec:zak}

\subsection{Zak Transform and the Beam-Delay Map}

At the UE, the received block is arranged into a $P\times P$ array
indexed by the residue $p$ and the period $r$, and a DFT is taken along
$r$ \cite{bolcskei1997discrete}. Using the sign convention for which the
output index coincides with the beam index,
\begin{equation}
Z[p,b]=\frac{1}{\sqrt P}\sum_{r=0}^{P-1}y[p+rP]\,e^{\jj2\pi br/P}.
\label{eq:zak}
\end{equation}
The transform is unitary, so the noise $Z_w[p,b]\sim\mathcal{CN}(0,\sigma^2)$
stays white, and it requires $P$ FFTs of size $P$, i.e.,
$\mathcal{O}(P\log P)$ operations.

Take one path with gain $\alpha$, spatial frequency $\psi$, delay $\tau$,
and no Doppler, $y[n]=\alpha\,g[\md{n-\tau}{N}]+w[n]$. Write
$p-\tau=p'+r_0P$ with $p'=\md{p-\tau}{P}$ and
$r_0=\lfloor(p-\tau)/P\rfloor$. By \eqref{eq:focus} and \eqref{eq:poly},
\begin{equation}
g[p+rP-\tau]=\frac{c_u[p']}{\sqrt{N_t}}\,D_{N_t}\big(P\psi-b_{p'}\big)\,
e^{-\jj2\pi(r+r_0)\,b_{p'}/P},
\label{eq:z1}
\end{equation}
which is a complex exponential in $r$. After substitution into
\eqref{eq:zak}, the sum over $r$ reduces to $P\,\delta_P[b-b_{p'}]$, and
\begin{multline}
Z[p,b]=\alpha\sqrt{\tfrac{P}{N_t}}\,c_u[p']\,D_{N_t}\big(P\psi-b_{p'}\big)\,
e^{-\jj2\pi r_0b_{p'}/P}\\
\times\delta_P\big[b-b_{p'}\big]+Z_w[p,b].
\label{eq:z3}
\end{multline}
Each residue therefore contains the path in a single column, namely the
beam that was radiated $\tau$ samples earlier. In column $b$, the delta
selects $p'=p_b$, i.e., the residue $p=\md{p_b+\tau}{P}$. A delay thus
shifts the energy along $p$ without changing the beam column. In this
case $r_0=-\lfloor(p_b+\tau)/P\rfloor$, and summation over the paths
yields
\begin{multline}
Z\big[\md{p_b+\tau}{P},b\big]=\sqrt{\tfrac{P}{N_t}}\,c_u[p_b]\,
e^{\jj2\pi b\lfloor(p_b+\tau)/P\rfloor/P}\\
\times\sum_{\ell:\,\tau_\ell=\tau}\alpha_\ell\,D_{N_t}(P\psi_\ell-b)+Z_w.
\label{eq:zak_io}
\end{multline}
Since the two unit-modulus factors are known at the receiver, they can be
removed by defining the re-indexed array
\begin{equation}
H[\tau,b]\triangleq c_u^*[p_b]\,
e^{-\jj2\pi b\lfloor(p_b+\tau)/P\rfloor/P}\,
Z\big[\md{p_b+\tau}{P},b\big],
\label{eq:Hdef}
\end{equation}
and, with \eqref{eq:g2} and \eqref{eq:htap},
\begin{equation}
H[\tau,b]=\sqrt{P}\,\mb{h}^\Hm[\tau]\mb{f}_b+W[\tau,b] .
\label{eq:H}
\end{equation}
For each $b$, $\tau\mapsto\md{p_b+\tau}{P}$ visits every residue once, so
\eqref{eq:Hdef} is a unitary permutation and $W[\tau,b]$ is white.

A single ACTF block thus provides the beamspace channel impulse response
over $P$ beams and $P$ taps with a gain of $\sqrt P$. In the Zak plane,
each path lies on the diagonal $p=\md{p_b+\tau_\ell}{P}$; the position
along the diagonal gives the angle and its offset gives the delay
(Fig.~\ref{fig:zak}). The beam profile does not depend on the delay, and
paths with different delays fall in different rows of $H$ even when they
are less than a beamwidth apart (Fig.~\ref{fig:zak_d}), which a
power-based sweep cannot resolve. Delays outside the window alias to row
$\md{\tau}{P}$.

The map is also sparse when the delay is an integer, while
fractional delay will cause a Dirichlet-like spread, and along the beam axis three to four
cells hold 90\% of the energy for any angle with $P=28$, while the
extra $P-N_t$ beam dimensions carry only noise.

\subsection{Antenna-Domain Channel and Link to LS}
\label{sec:ls}

Multiplying \eqref{eq:H} by $\mb{f}_b^\Hm$, summing over $b$, and using
$\sum_b\mb{f}_b\mb{f}_b^\Hm=(P/N_t)\mb{I}_{N_t}$,
\begin{equation}
\hat{\mb{h}}^\Hm[\tau]=\frac{N_t}{P^{3/2}}\sum_{b=0}^{P-1}H[\tau,b]\,
\mb{f}_b^\Hm ,
\label{eq:ls}
\end{equation}
which is unbiased with error covariance
$(N_t^2/P^3)\sigma^2(P/N_t)\mb{I}=(\sigma^2N_t/N)\mb{I}$ and requires one
$P$-point FFT per row. The same estimate can be obtained by periodic
correlation. Inserting \eqref{eq:xm} into \eqref{eq:rx} and correlating
with the delayed root, $\rho[k]\triangleq N^{-1}\sum_ny[n]c_u^*[\md{n-k}{N}]$,
the ideal autocorrelation of $c_u$ gives
\begin{equation}
\sqrt{N_t}\,\rho[mP+\tau]=\big[\mb{h}^\Hm[\tau]\big]_m+\text{noise},
\label{eq:c2}
\end{equation}
since the lags $mP+\tau$ are distinct for $\tau<P$. This is the LS
estimate of cyclic-shift CAZAC training \cite{fragouli2003training,
barhumi2003optimal}, and we verified numerically that it is identical to
\eqref{eq:ls}, noise included. ACTF thus achieves the minimum error
covariance for energy $N$ \cite{biguesh2006training}, and the Zak
formulation adds the beamspace organization and the Doppler invariants
of Section~\ref{sec:doppler}. A fractional delay, being a superposition
of integer-delayed copies weighted by an interpolation kernel, spreads
the energy over adjacent rows and leaves the beam profile unchanged.
With a delay of one sample per antenna, the lags $m+\tau$ of paths
less than $N_t$ samples apart overlap, so a circulating code cannot
separate the per-antenna taps in multipath.

\subsection{Estimators and Cram\'er-Rao Bound}
\label{sec:estimators}

\subsubsection{Delay detection and ML angle}
For a dominant path with unknown $\alpha$, the generalized likelihood
ratio test (GLRT) over $(\tau,\psi)$ projects each row onto the
$N_t$-dimensional signal subspace,
\begin{equation}
\hat\tau=\argmax_{\tau}\;\max_{\psi}\big|\mb{a}^\Hm(\psi)\,
\hat{\mb{h}}[\tau]\big|^2 ,
\label{eq:glrt}
\end{equation}
where the inner maximization is carried out with a zero-padded FFT.
Given $\hat\tau$, the ML angle maximizes the same periodogram
\cite{rife1974single}, refined by a local search; for a fractional
delay, the periodograms of rows $\hat\tau$ and $\hat\tau\pm1$ are added
first. When several
paths share a tap, subspace methods can be applied after spatial
smoothing over the antennas \cite{schmidt1986multiple}, since one block
provides a single snapshot per tap. In multipath channels, the
cells with $|H[\tau,b]|^2\le\sigma^2\ln(M/P_{\rm fa})$ are set to zero
before \eqref{eq:ls}, where $M$ is the number of cells and $P_{\rm fa}$
the probability of a false cell in the map ($10.6\sigma^2$ for
$M=P^2/2$ and $P_{\rm fa}=0.01$).

\subsubsection{Closed form}
Let $b_1=\argmax_b|H[\hat\tau,b]|$, $b_2$ its larger neighbor, and
$\epsilon\in[0,\tfrac12]$ the distance from $b_1$ to $P\psi$ toward
$b_2$. For $P=N_t$, \eqref{eq:dir} and $\sin(\pi(1-\epsilon))=\sin(\pi\epsilon)$
give the ratio $a\triangleq|H[\hat\tau,b_2]|/|H[\hat\tau,b_1]|=
\sin(\pi\epsilon/N_t)/\sin(\pi(1-\epsilon)/N_t)$. Expanding the
denominator and dividing by $\cos(\pi\epsilon/N_t)$ gives
$\tan(\pi\epsilon/N_t)[1+a\cos(\pi/N_t)]=a\sin(\pi/N_t)$, i.e.,
\begin{equation}
\hat\epsilon=\frac{N_t}{\pi}\arctan\frac{a\sin(\pi/N_t)}{1+a\cos(\pi/N_t)},
\qquad P\hat\psi=b_1\pm\hat\epsilon,
\label{eq:cf}
\end{equation}
where the sign is that of $b_2-b_1$. The estimator is exact in the absence
of noise and relies on magnitudes only, so it is also applicable to RSRP
measurements. For $P>N_t$, the monotone ratio is inverted numerically,
and for large $N_t$ the expression reduces to the two-bin interpolator
$\hat\epsilon\approx a/(1+a)$ \cite{rife1974single}.

\subsubsection{CRB}
For one path with known delay and unknown $(\alpha,\psi)$, let
$\mb{g}(\psi)=[\mb{a}^\Hm(\psi)\mb{x}[n]]_{n=0}^{N-1}$. The Fisher
information for $\psi$ after eliminating $\alpha$ is
\cite{kay1993fundamentals}
$J=(2|\alpha|^2/\sigma^2)(\|\dot{\mb{g}}\|^2-|\mb{g}^\Hm\dot{\mb{g}}|^2/
\|\mb{g}\|^2)$. With \eqref{eq:iso} and
$\dot{\mb{a}}=\jj2\pi\,{\rm diag}(0,\ldots,N_t-1)\mb{a}$,
$\|\mb{g}\|^2=N$, $\|\dot{\mb{g}}\|^2=(N/N_t)4\pi^2\sum_mm^2$, and
$|\mb{g}^\Hm\dot{\mb{g}}|=(N/N_t)2\pi\sum_mm$, so the bracket is
$(N/N_t)4\pi^2\sum_m(m-\bar m)^2=(N/N_t)4\pi^2N_t(N_t^2-1)/12$ and
\begin{equation}
{\rm CRB}(\psi)=\frac{3}{2\pi^2N\gamma(N_t^2-1)},\;\;
{\rm CRB}(\theta)=\frac{{\rm CRB}(\psi)}{(d/\lambda)^2\cos^2\theta}.
\label{eq:crb}
\end{equation}
Since only $\mb{R}=(N/N_t)\mb{I}$ enters the derivation, the bound
applies to any isotropic training with energy $N$. An adaptive scheme
that steers its later probes toward the UE is not isotropic and can fall
below \eqref{eq:crb}, at the cost of feedback between its stages.

\subsubsection{Equal-energy coherent sweep}
A coherent sweep that dwells $P$ samples on each of the $P$ beams
yields $z_b=\sqrt P\,\mb{h}^\Hm[0]\mb{f}_b+w_b$, with the statistics of
row $\tau=0$ of \eqref{eq:H}. For equal energy, ACTF is therefore not
more accurate than such a sweep or than other orthogonal multi-port
pilots (cf.\ \eqref{eq:c2}); its advantages are the sample-level dwell,
the delays and per-tap channel, constant-modulus antennas, and the
Doppler invariants of the next section.

\section{Doppler, CFO, and the Up/Down-Chirp Pair}
\label{sec:doppler}

\subsection{Zak Transform Under Intra-Block Doppler}
\label{sec:dop_effect}

Chirps translate frequency offsets into time shifts, which is why NR
restricts the ZC cyclic shifts of random access at high speed
\cite{3gpp38211}. Let
$y[n]=\alpha\,e^{\jj2\pi\nu n/N}g[\md{n-\tau}{N}]+w[n]$. At $n=p+rP$ the
Doppler factor splits as $e^{\jj2\pi\nu p/N}e^{\jj2\pi\nu r/P}$.
Repeating the steps leading to \eqref{eq:z3} with $b_0=b_{p'}$, the sum
over $r$ becomes the Dirichlet kernel with $P$ terms, $D_P(b_0-\nu-b)$,
whose magnitude $|\sin(\pi z)/\sin(\pi z/P)|$ is $P$ at $z=0$ and $0$ at
other integers. Writing $b=b_0-k$ with integer $k$, the noiseless part
$\bar Z$ of the Zak array satisfies
\begin{equation}
|\bar Z[p,b_0-k]|=\frac{|D_P(k-\nu)|}{P}\,|\alpha|\sqrt{\tfrac{P}{N_t}}\,
\big|D_{N_t}(P\psi-b_0)\big|,
\label{eq:dp3}
\end{equation}
i.e., the energy of residue $p$ is moved to the columns $b_0-k$,
predominantly for the integer $k$ nearest to $\nu$. Column $b=b_0-k$ is
read as beam $b$, whose residue is, by \eqref{eq:pb},
$p_b=\md{p_{b_0}+uk}{P}$, while the residue itself is
$p=\md{p_{b_0}+\tau}{P}$. The re-indexing \eqref{eq:Hdef} therefore
assigns the cell to row $\md{\tau-uk}{P}$, and with $b_0=b+k$,
\begin{equation}
\big|\bar H_u[\tau-uk,\,b]\big|=\frac{|D_P(k-\nu)|}{P}\,
\big|\sqrt P\,\alpha\,\mb{a}^\Hm(\psi)\,\mb{f}_{b+k}\big|
\label{eq:doppler}
\end{equation}
for every integer $k$ (indices modulo $P$; $H_u$ is the map for root
$u$, and the bar again denotes its noiseless part). Row $\tau-uk$ thus
contains the true beam profile shifted by $k$ beams and weighted by
$|D_P(k-\nu)|/P$. For $|\nu|<\tfrac12$, the strongest row is the correct
one with an unbiased profile, and a fractional offset only leaks energy
into the neighboring rows (at most $3.9$\,dB, recoverable by combining
two rows). For $|\nu|\ge\tfrac12$, a single block errs by $k$ beams in
angle and $uk$ samples in delay. With $T_b=8.33\,\mu$s, $\nu=1$ is an
offset of 120\,kHz, or $4.3$\,ppm at 28\,GHz, a realistic value before
frequency synchronization.

\subsection{Doppler Invariants and the Up/Down Pair}
\label{sec:pair}

From any row of \eqref{eq:doppler}, the receiver obtains the delay
$\tau-uk$ and the beam peak $P\psi-k$. Since
$(\tau-uk)-u(P\psi-k)=\tau-uP\psi$, the Doppler term cancels, and
\begin{equation}
I_u\triangleq\md{\tau-uP\psi}{P}
\label{eq:invariant}
\end{equation}
does not depend on the row or on $\nu$. The up-chirp provides
$I_+=\tau-P\psi$, while the down-chirp provides $I_-=\tau+P\psi$. In the
proposed pair protocol, one block of each type is transmitted, the delay
is detected in each block with \eqref{eq:glrt} over all $\tau<P$, the
beam peaks $P\hat\psi_\pm$ are estimated, and
$\hat I_+=\md{\hat\tau_+-P\hat\psi_+}{P}$ and
$\hat I_-=\md{\hat\tau_-+P\hat\psi_-}{P}$ are computed. Because
$\hat I_++\hat I_-\equiv2\tau\pmod P$, a delay in the range $0\le\tau<P/2$
(timing offset included) is obtained as
\begin{equation}
\tau=\md{\tfrac12(\hat I_++\hat I_-)}{P/2},\qquad
P\psi=\md{\hat I_{-}-\tau}{P},
\label{eq:pair_l}
\end{equation}
where, under noise, only $\tau$ is rounded to an integer and $P\psi$ is
kept continuous. The integer Doppler of the up-chirp row follows as
\begin{equation}
\hat k=\md{P\psi-P\hat\psi_++P/2}{P}-P/2 ,
\label{eq:pair_k}
\end{equation}
which is unambiguous for $|\nu|<P/2$; the fractional part of $\nu$
follows from the ratio of two adjacent rows as in \eqref{eq:cf}. The
condition $\tau<P/2$ requires $P\ge2\tau_{\max}$ and a timing accuracy of
$P/2-\tau_{\max}$ samples, available from the NR primary synchronization
signal; otherwise, $P\psi$ is mirrored by $P/2$. Similar to up/down LFM
pairs in radar \cite{levanon2004radar}, a Doppler shift moves both
arrival times in the same direction, whereas the angle moves them in
opposite directions.

\subsubsection{Integer-shift refinement}
When a fractional delay places the up- and down-chirp rows on
$\lfloor\tau\rfloor$ and $\lceil\tau\rceil$, the rounding in
\eqref{eq:pair_l} biases $P\psi$ by half a beam. By \eqref{eq:doppler},
however, an offset moves the beam peak of a row by an integer, $k_+$ or
$k_-$, whereas a fractional delay changes only the row. Hence,
$\Delta k=k_{-}-k_{+}$ is obtained by rounding $P\hat\psi_+-P\hat\psi_-$, and
\begin{equation}
(\hat\tau_{-}-\hat\tau_{+})-\Delta k=2k_{+}+s,
\label{eq:pair_int}
\end{equation}
where $s\in\{-1,0,1\}$ is the row split caused by a fractional delay.
An even left-hand side gives $s=0$; for an odd one, $s$ is the sign
that puts more energy into rows $\hat\tau_{+}+s$ and $\hat\tau_{-}-s$.
Then $P\psi$ is the circular mean of $P\hat\psi_++k_+$ and
$P\hat\psi_-+k_-$, and $\tau=\md{\hat\tau_++k_+}{P}$ is resolved
modulo $P$ instead of $P/2$, provided that
$|\hat\tau_{-}-\hat\tau_{+}|<P/2$, i.e., for offsets up to about $P/4$
cycles per block (seven 120-kHz subcarriers for $P=28$).

\subsubsection{Several paths and the nature of the offset}
When the offset is common to all paths, as for the CFO of the UE, all
paths are displaced by the same integers. The strongest rows of the two
maps are therefore paired by keeping the pairing whose shifts agree,
which recovers all resolvable paths, whereas a dominant-path pair can
combine different paths of similar power. At a UE, the pair
estimates the total offset, i.e., the CFO plus the Doppler of the path,
which cannot be separated from a single link; the physical velocity is
only identifiable in the monostatic setting of Section~\ref{sec:sensing}.

\begin{figure*}[!t]
\centering
\subfloat[Angle RMSE versus SNR]{\includegraphics[width=0.32\textwidth]{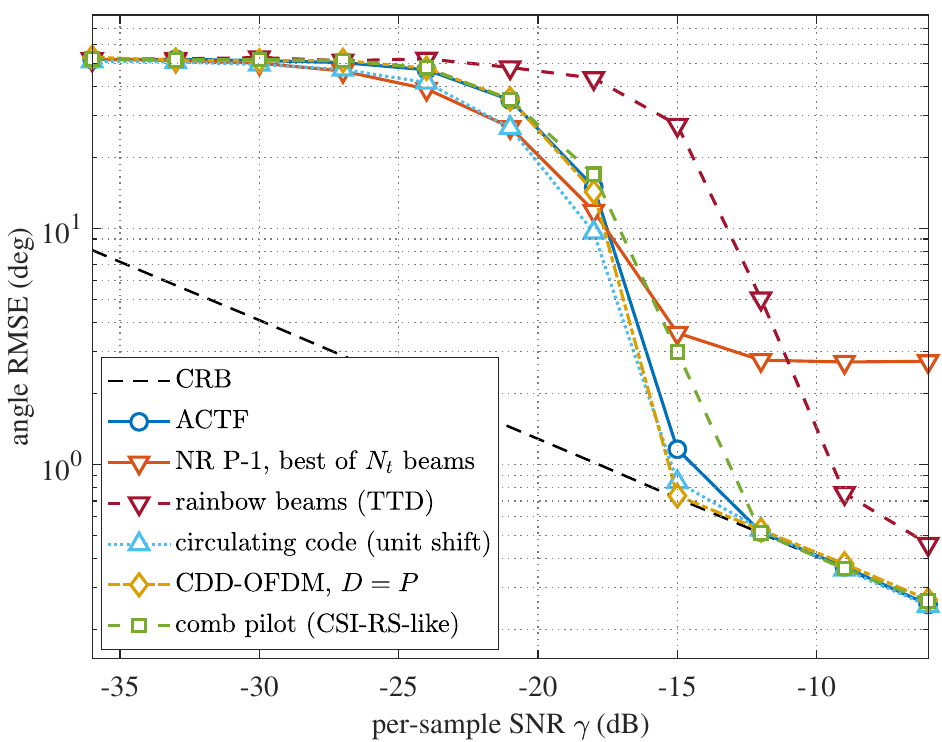}\label{fig:res_rmse}}\hfill
\subfloat[Spectral efficiency versus SNR]{\includegraphics[width=0.32\textwidth]{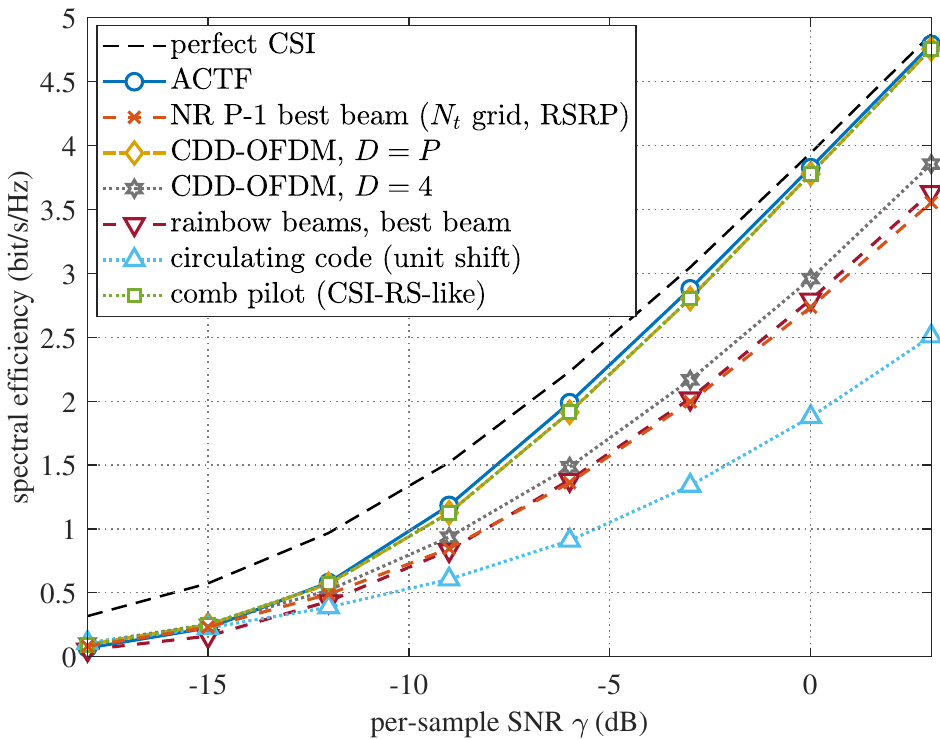}\label{fig:res_se}}\hfill
\subfloat[Acquisition latency versus SNR]{\includegraphics[width=0.32\textwidth]{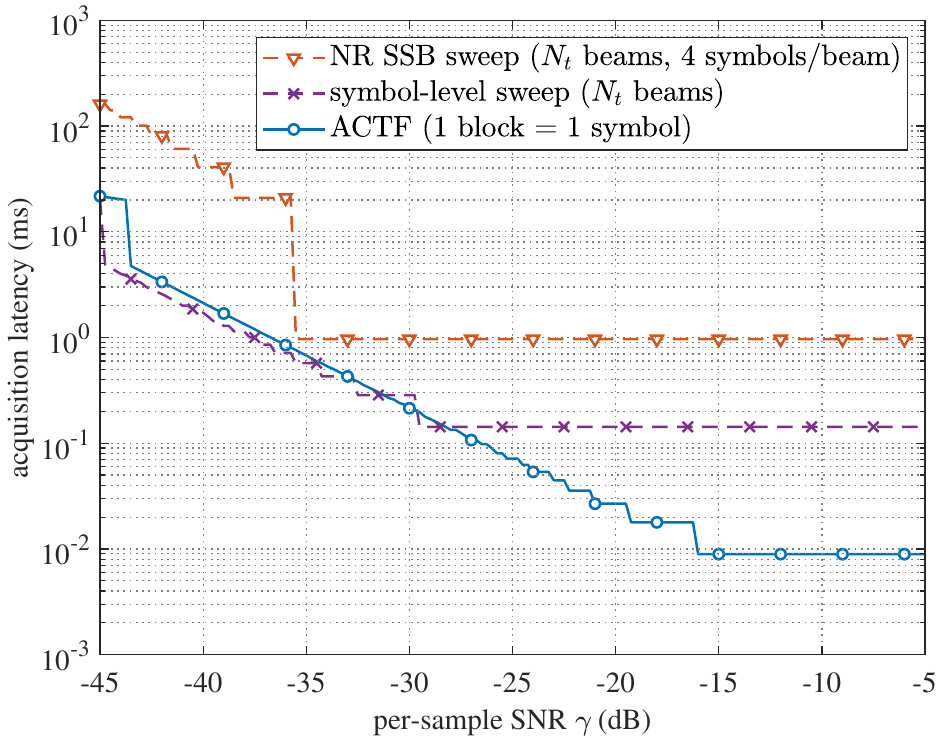}\label{fig:res_latency}}
\caption{Communication performance of ACTF and of other single-symbol
pilots of equal energy ($N_t=16$, $P=28$, $N=784$). (a) Angle RMSE, one
path with unknown delay. (b) Spectral efficiency of an OFDM data phase
whose precoder is obtained from one training block (comb pilot and CDD
with $D=P$ nearly coincide with ACTF). (c) Time to identify the correct beam
with probability $0.99$, with one 5-ms window of consecutive symbols
every 20\,ms.}
\label{fig:results_comm}
\end{figure*}

\subsection{A Non-Coherent Receiver Immune to a Common CFO}
\label{sec:nc}

Define the residue energy
\begin{equation}
E_u[p]\triangleq\sum_{r=0}^{P-1}|y[p+rP]|^2 .
\label{eq:Edef}
\end{equation}
A frequency offset that is common to all paths multiplies $y[n]$ by a
unit-modulus factor, so that neither the offset nor the carrier phase
affects $E_u[p]$. By \eqref{eq:z1},
$y[p+rP]=\sum_\ell A_\ell e^{-\jj2\pi rb_{p-\tau_\ell}/P}$ with
$|A_\ell|=|\alpha_\ell||D_{N_t}(P\psi_\ell-b_{p-\tau_\ell})|/\sqrt{N_t}$.
Summing $|y[p+rP]|^2$ over $r$, the cross-terms contain
$\sum_re^{-\jj2\pi r(b_{p-\tau_\ell}-b_{p-\tau_{\ell'}})/P}$, which vanishes
unless $\tau_\ell\equiv\tau_{\ell'}$, so for distinct delays
\begin{equation}
\E\{E_u[p]\}=\frac{P}{N_t}\sum_\ell|\alpha_\ell|^2\big|D_{N_t}\big(P\psi_\ell-
b_{p-\tau_\ell}\big)\big|^2+P\sigma^2 .
\label{eq:energy}
\end{equation}
Each path gives a Dirichlet-shaped bump peaking at
$p=\md{I_{u,\ell}+P/2}{P}$. The non-coherent pair estimator correlates
$E_+[p]$ and $E_-[p]$ with the template $|D_{N_t}(\cdot)|^2$, subtracts
$P/2$ from the peak positions to obtain $\hat I_\pm$, and applies
\eqref{eq:pair_l}. No frequency synchronization or channel phase is needed, which
addresses limitation~L4, at the cost of a non-coherent loss at low SNR;
for path-dependent Doppler, the cross-terms remain small when the
Doppler spread is small.

\section{Extension to Monostatic Sensing}
\label{sec:sensing}

Let the gNB also receive with a co-located $N_r$-element half-wavelength
ULA in full duplex, with the direct leakage at $\tau=0$ suppressed. It
transmits $N_b$ blocks every $T_{\rm rep}=T_b+T_{\rm cp}$. Target $\ell$
has reflectivity $\alpha_\ell$, spatial frequency $\psi_\ell$,
round-trip delay $\tau_\ell$, and Doppler $f_\ell=2v_\ell/\lambda$. At
receive element $i$ and block $t$,
\begin{multline}
y_{i}[n,t]=\sum_\ell\alpha_\ell\,e^{\jj2\pi f_\ell(tT_{\rm rep}+nT_s)}
e^{\jj2\pi i\psi_\ell}\\
\times\mb{a}^\Hm(\psi_\ell)\mb{x}\big[\md{n-\tau_\ell}{N}\big]
+w_i[n,t],
\label{eq:sens_rx}
\end{multline}
which, for fixed $(i,t)$, has the form \eqref{eq:rx} with intra-block
Doppler $f_\ell T_b$. For $|f_\ell T_b|<\tfrac12$, \eqref{eq:H} and
\eqref{eq:ls}, scaled by $\sqrt{P/N_t}$, give
\begin{equation}
V[t,i,\tau,m]\simeq\sqrt{\tfrac{P}{N_t}}\sum_{\ell:\tau_\ell=\tau}
\alpha_\ell\,e^{\jj2\pi f_\ell tT_{\rm rep}}\,e^{\jj2\pi(i-m)\psi_\ell}
+\text{noise}
\label{eq:virtual}
\end{equation}
for $m<N_t$, with white noise of variance $\sigma^2/P$. For each range
bin this is a virtual ULA with elements at $s=i-m$ ($N_t+N_r-1$ distinct
positions) observed over $N_b$ slow-time samples. A 2-D FFT over $(t,s)$ yields the range-angle-Doppler cube, followed by
a local ML refinement.
The range resolution is $c/(2F_s)$, the unambiguous range $Pc/(2F_s)$,
the unambiguous velocity $|v|<\lambda/(4T_{\rm rep})$, and the velocity
resolution $\lambda/(2N_bT_{\rm rep})$.

For a single target in its own range bin, each entry of
\eqref{eq:virtual} has an SNR of $\gamma P^2/N_t$ and the phase
$2\pi(ftT_{\rm rep}+s\psi)$. Repeating the CRB steps of
Section~\ref{sec:estimators} with the phase index $s$, and using that
$i$ and $m$ range independently,
$\sum_{i,m}(s-\bar s)^2=N_tN_r[(N_r^2-1)+(N_t^2-1)]/12$, so
\begin{equation}
{\rm CRB}(\psi)=\frac{3}{2\pi^2\gamma N N_bN_r\,(N_r^2+N_t^2-2)}.
\label{eq:crb_sens_psi}
\end{equation}
With the phase index $tT_{\rm rep}$ and $\sum_t(t-\bar t)^2=N_b(N_b^2-1)/12$,
\begin{equation}
{\rm CRB}(v)=\Big(\frac{\lambda}{2}\Big)^2
\frac{3}{2\pi^2\gamma N N_r T_{\rm rep}^2N_b(N_b^2-1)} .
\label{eq:crb_sens_v}
\end{equation}
Both parameters are decoupled since the phase indices are centered, and
the transmit aperture contributes through $N_t^2$, here with
constant-modulus antennas and the same pilot that serves the UEs.

\section{Practical Considerations and NR Integration}
\label{sec:practical}

\subsubsection{Numerology}
Antenna $m$ can generate \eqref{eq:xm} by mapping the $N$-point DFT of
$c_u[n]$ onto $N$ contiguous subcarriers with a phase ramp of slope
$-2\pi mP/N$, as in DFT-spread OFDM \cite{3gpp38211}. At
$F_s=N\Delta f$, the block lasts one OFDM symbol with the standard CP,
and $N=P^2$ must not exceed the usable subcarriers. With 120-kHz spacing, a 100-MHz carrier
(792 subcarriers) gives $P=28$ ($N=784$, $F_s=94.08$\,MHz), and a
400-MHz carrier gives $P=56$. An ACTF block can hence be placed in a
symbol otherwise used for SSB or CSI-RS without modifying the frame
structure.

\subsubsection{Energy efficiency and hardware}
Each antenna has constant modulus at the sampling instants and the
envelope of a single chirp, so power amplifiers can operate close to
saturation \cite{joung2015survey}, unlike multi-port OFDM CSI-RS. ACTF
targets fully digital arrays \cite{yang2018digital,kang2024cellular}; a
hybrid array can apply it across its RF chains. A UE with $N_r$ digital chains applies the
Zak receiver per chain and avoids joint Tx-Rx sweeping.

\subsubsection{Multi-cell operation and limitations}
Different roots do not separate cells, since a block with another root
also creates path-like cells in $H_u$, so inter-cell interference needs
time or frequency orthogonalization or scrambling, left for future
work. The delay window is $P$ taps for a single block and for the
refined pair ($P/2$ for \eqref{eq:pair_l} and the non-coherent pair),
the model assumes the far field and a narrowband array, and feeding the
beam-delay channel back requires a CSI report whose size grows with the
number of significant cells of $H$.

\section{Numerical Results}
\label{sec:results}

Unless stated otherwise, $f_c=28$\,GHz, $\Delta f=120$\,kHz, $N_t=16$,
$d=\lambda/2$, and $P=28$ ($N=784$, $F_s=94.08$\,MHz, $T_b=8.33\,\mu$s,
normal CP), so one block occupies one OFDM symbol. Angles are uniform in
$[-60^\circ,60^\circ]$ and delays uniform in $\{0,\ldots,P/2-1\}$ and
unknown; the GLRT \eqref{eq:glrt} searches $\tau<P/2$. All schemes use
the same energy ($N$ samples at unit power), $\gamma$ is the per-sample
SNR defined in Section~\ref{sec:model}, and each point averages 2000 to
$10^4$ Monte Carlo trials. NR P-1 sweeps $N_t$ DFT beams for $N/N_t$ samples
each and picks the strongest 1-dB-quantized RSRP \cite{3gpp38133}. The other pilots are a comb pilot (port $m$ on the subcarriers
$k\equiv m\pmod{N_t}$, as in multi-port CSI-RS), CDD-OFDM (the same QPSK
symbol with cyclic delay $mD$, $D=P$ or $4$), a circulating code (delay
of one sample per antenna, same ZC root) \cite{babur2013space}, and
ideal TTD rainbow beams with power-based angle estimation
\cite{boljanovic2021fast}; the coherent pilots use the same GLRT and ML
estimator.

\subsection{Angle Accuracy and Spectral Efficiency}

In Fig.~\ref{fig:res_rmse}, the ACTF ML estimator attains the CRB
\eqref{eq:crb} for $\gamma\ge-12$\,dB 
although the delay is unknown. The comb pilot, CDD with $D=P$, and the
circulating code, also isotropic trainings of energy $N$, reach the same
bound with thresholds within 1-2\,dB.
Rainbow beams reach their threshold about 5\,dB later and remain
$1.8$ times above the bound at $-6$\,dB, because the angle is inferred
from received power only. NR P-1 saturates at $2.7^\circ$ because of its
$N_t$-beam grid, and RSRP interpolation lowers this floor only to
about $1^\circ$. 

Fig.~\ref{fig:res_se} evaluates an OFDM data phase (1024 subcarriers)
over a clustered channel (3 clusters $\times$ 5 rays, Laplacian angular
spread of $3^\circ$, taps $<12$) whose per-subcarrier MRT precoder is
designed from one training block. The thresholded per-tap
estimate of every multi-tap pilot is fed back ideally, so the comparison
with single-beam schemes shows the value of the information lost in
L1-RSRP reporting (L2), not a comparison with NR Type-II CSI. ACTF, the comb pilot,
and CDD with $D=P$ achieve about 3.8\,bit/s/Hz at $\gamma=0$\,dB, close
to 3.9 with perfect CSI. CDD with $D=4$ (2.95) and the circulating code
(1.9) lose because their antenna channels overlap when the delay spread
exceeds the shift.
The best NR P-1 beam and the best rainbow beam reach about
2.7-2.8\,bit/s/Hz, so ACTF provides a gain of about 40\%.

\subsection{Acquisition Time}

Fig.~\ref{fig:res_latency} shows the time to identify the correct DFT
beam with probability $0.99$. The required single-block SNR is
$-16.1$\,dB for ACTF (delay unknown) and $-17.6$\,dB for a coherent
$N_t$-beam sweep of equal energy, and energy is converted to time with
one 5-ms window of 120-kHz symbols every 20\,ms for all schemes. The
symbol-level sweep dwells an integer number of symbols per beam, and the
NR sweep sends $N_t$ four-symbol SSBs (Case D, 0.96\,ms). At low SNR all
schemes are energy-limited, and ACTF needs 1.2-1.4$\times$ more time than the
symbol-level sweep because of its 1.5-dB threshold penalty. Above about
$-30$\,dB the sweeps become dwell-limited, whereas ACTF improves until
one block suffices: $8.9\,\mu$s versus $143\,\mu$s ($16\times$) and
$0.96$\,ms ($108\times$). These factors depend on the assumed burst
configuration and stem from sample-level beam switching, so another
single-symbol orthogonal pilot, such as the comb pilot, would achieve a
comparable time.

\begin{figure*}[!t]
\centering
\subfloat[Angle RMSE versus Doppler/CFO]{\includegraphics[width=0.32\textwidth]{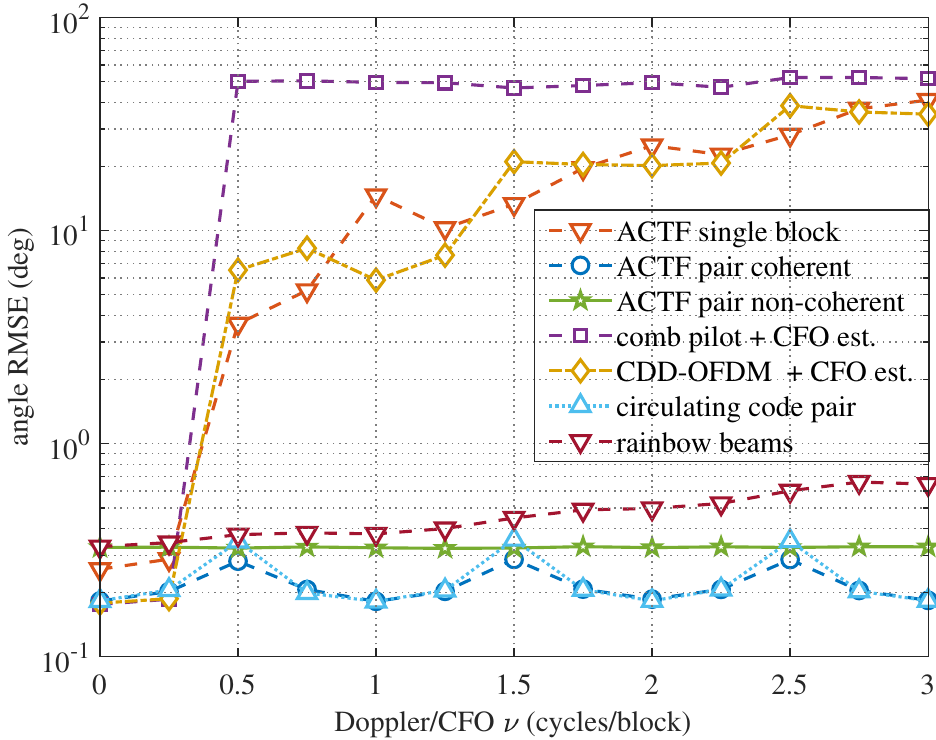}\label{fig:res_dop_angle}}\hfill
\subfloat[Delay error probability versus Doppler/CFO]{\includegraphics[width=0.32\textwidth]{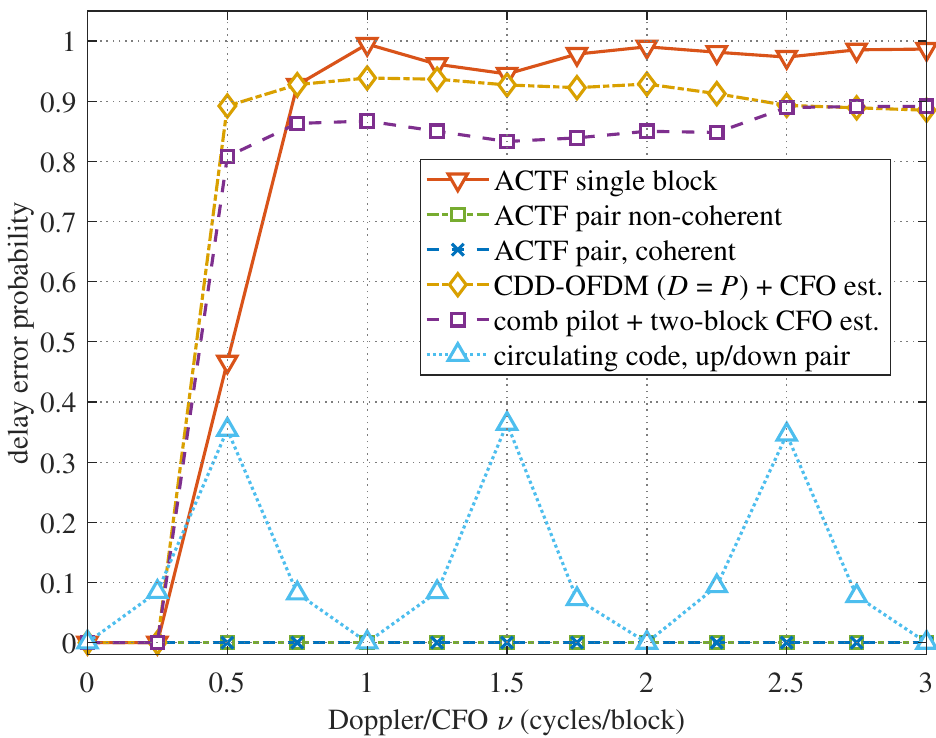}\label{fig:res_dop_delay}}\hfill
\subfloat[Sensing RMSE versus SNR]{\includegraphics[width=0.32\textwidth]{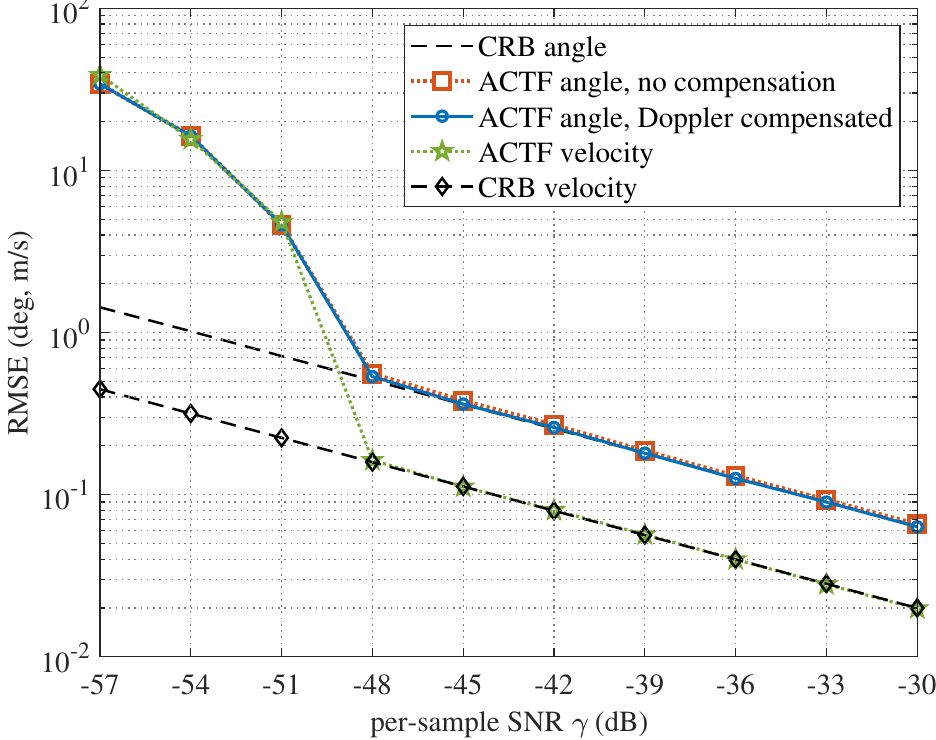}\label{fig:res_sensing}}
\caption{Robustness and sensing performance ($N_t=16$). (a), (b) Common
Doppler/CFO $\nu$ at $\gamma=-6$\,dB ($P=28$, delay and angle unknown,
two blocks per scheme except the single ACTF block; $\nu=1$ is a
120-kHz offset). (c) Monostatic
sensing ($P=64$, $N_r=8$, $N_b=64$, two random targets): angle and
velocity RMSE with the CRBs
\eqref{eq:crb_sens_psi}-\eqref{eq:crb_sens_v}.}
\label{fig:results_robust}
\end{figure*}

\subsection{Robustness to Doppler and CFO}
\label{sec:res_doppler}

Figs.~\ref{fig:res_dop_angle} and \ref{fig:res_dop_delay} compare the
pilots at $\gamma=-6$\,dB. All schemes use two blocks (an up/down pair
for ACTF and the circulating code, two identical blocks otherwise),
except the single ACTF block, which has half the energy. As expected
from \eqref{eq:doppler}, the single block is unbiased for
$\nu<\tfrac12$ and selects row $\tau-uk$ otherwise, with a delay error
probability above $0.93$ for $\nu\ge0.75$. The comb and CDD pilots first
apply the classical two-block offset estimate, which is unambiguous only for
$|\nu|<1/(2\cdot1.07)\approx0.47$ with the normal CP, so they match the
ACTF pairs for $\nu\le0.25$. Beyond this value,
the residual offset of almost one subcarrier moves the comb of antenna
$m$ onto that of antenna $m+1$, which permutes the antenna labels, and
both pilots miss the delay in 80-94\% of the trials. In NR, the integer
part of such offsets is removed beforehand by the synchronization
procedure, so these curves describe acquisition before frequency
synchronization, which the ACTF pairs do not need. The coherent pair,
with the refinement \eqref{eq:pair_int}, stays within
$0.18^\circ$-$0.30^\circ$ and the non-coherent pair at about
$0.33^\circ$, both without delay errors. The circulating-code pair has a
similar angle accuracy, but it misses the delay in up to 37\% of the
trials at half-integer $\nu$, where its correlation peak splits between
two lags, and rainbow beams degrade from $0.32^\circ$ to $0.65^\circ$ and provide
no delay. With
Fig.~\ref{fig:res_se}, ACTF is thus the only pilot in the comparison
that provides the multipath channel and tolerates offsets of several
subcarriers.

\subsection{Monostatic Sensing}

We use $P=64$ at $F_s=122.88$\,MHz (range resolution 1.22\,m,
unambiguous range 78\,m), $N_r=8$, and $N_b=64$ blocks with
$T_{\rm rep}=35.7\,\mu$s (unambiguous velocity $\pm75$\,m/s, resolution
2.3\,m/s). Two targets are placed in random range bins, with angles in
$[-50^\circ,50^\circ]$ and velocities in $[-40,40]$\,m/s. In
Fig.~\ref{fig:res_sensing}, the angle and velocity errors follow the
CRBs \eqref{eq:crb_sens_psi}-\eqref{eq:crb_sens_v} above about
$-48$\,dB, where the correct range bin is detected in more than 99\% of
the trials, owing to the processing gain $NN_rN_b$ of about 63\,dB.
Intra-block Doppler compensation gives no visible gain here, because
$|f_\ell T_b|\le0.25$.

\section{Conclusion}
\label{sec:conclusion}

This paper has shown that cyclic shifts of a length-$P^2$ Zadoff-Chu
sequence by multiples of $P$ across a digital array produce an exact
beam sweep at the sampling rate. At a single-antenna UE, the Zak
transform arranges the optimal LS estimate into a beam-delay map, which
yields angle estimates at the CRB above threshold, the delay profile,
and the per-tap channel at FFT complexity. Doppler and CFO displace both
coordinates by the same integer, which an up/down-chirp pair removes
with a coherent or a non-coherent receiver. Among the
compared pilots of equal energy, only ACTF provides the multipath
channel and tolerates offsets of several subcarriers. With NR numerology,
one block fits in one OFDM symbol and reduces the acquisition time by
more than an order of magnitude when the link budget is not the limiting
factor. Future work includes multi-cell operation, hybrid architectures,
feedback of the beam-delay map, and the near-field and beam-squint
regimes.


\end{document}